# Quantitative Kinetics of Six Simultaneous Plastic Strain-Induced Phase Transformations between Ge-I, II, and III under High Pressures

Mrinmay Sahu[1*°], Sorb Yesudhas[1°], Valery I. Levitas[1,2*°], Achyut Dhar[3], Dean Smith[4], Changyong Park[4], Nenad Velisavljevic[4]

[1]Department of Aerospace Engineering, Iowa State University, Ames, Iowa 50011, USA

[2]Department of Mechanical Engineering, Iowa State University, Ames, Iowa 50011, USA

[3]Department of Aerospace Engineering and Mechanics, University of Minnesota, Minneapolis, Minnesota 55455, USA

[4]HPCAT, X-ray Science Division, Argonne National Laboratory, Argonne, Illinois 60439, USA

*Corresponding authors: msahu@iastate.edu, vlevitas@iastate.edu

°These authors contributed equally to this work.

## Abstract:

While pressure-induced phase transformations (PTs) in Ge are extensively studied, in situ research on plastic strain-induced PTs is very limited. Also, the kinetics of strain-induced PTs under high pressures were determined for $\alpha \rightarrow \omega$ PT in Zr only. Here, various surprising results were obtained under compression and torsion of Ge-I at 1 RPH in a Rotational Diamond Anvil Cell (RDAC). Ge-II appeared upon compression at applied pressure $p_{av}$=1.5 GPa, instead of 10.6 GPa under hydrostatic loading. Pressure in Ge-II is 9.1 GPa, i.e., 7.6 GPa higher than $p_{av}$=1.5 GPa, which confirms nucleation at a strong stress concentrator at the tip of a dislocation pileup. In contrast to previous studies, Ge-III appeared at torsion, at $p_{av}$=4.7 GPa, first as a reverse PT from Ge-II in the region of tensile stresses at the tip of dislocation pileup, leading to pressure in Ge-III 3.3 GPa lower than in Ge-II. Then Ge-III reached steady volume fraction $c_3$ =0.13-16 at 5.1-6.8 GPa, and sharply grew to $c_3$=0.77 at torsion above 7.2 GPa, mostly due to Ge-I→Ge-III PT. After further torsion, pressure increased to 10.6 GPa and completed PT to Ge-II. Developed mechanism-based kinetic equations for six direct-reverse PTs between three Ge phases perfectly describe experiments and give a deep insight into the rich “life” hidden from net measurements. Pressure axis is divided into six intervals by the PT pressures $p_{\varepsilon}^{i \rightarrow j}$ for initiation of the strain-induced PT from phase $i$ to $j$ ($i,j$=1,2,3), and all rates of individual PT $i \rightarrow j$, which cannot be defined in experiments, are found. In particular, for $p_{\varepsilon}^{1 \rightarrow 2} = 1.17 < p_{av} < p_{\varepsilon}^{3 \rightarrow 2} = 3.32$ GPa, direct-reverse Ge-I↔Ge-II and cyclic Ge-I→Ge-II→Ge-III→Ge-I PTs are revealed, resulting in $c_2$=0.01 and experimentally undetectable $c_3$. For $p_{\varepsilon}^{3\to 2} < p_{av} < p_{\varepsilon}^{3\to 1} = 4.92$ GPa, Ge-III→Ge-II adds, reaching $c_2$=$c_3$ =0.03. Above $p_{\varepsilon}^{3\to 1}$, Ge-III→Ge-I PT stops, leading to $c_3$ = 0.13-16. Above $p_{\varepsilon}^{1\to 3} = 6.60$ GPa, Ge-I→Ge-III PT starts, bringing $c_3$=0.72-0.77 for $p_{av}$=7.5-8.4, and above 10.6 GPa, PT to Ge-II is completed. Multiple hidden PTs must lead to significant transformation-induced plasticity that in turn promotes PTs and increases energy absorption. Single-phase Ge-III is obtained after unloading, suggesting an economic route for synthesis of Ge-III. Strain-controlled kinetic model allows prediction of how to manipulate loading path for the desired transformation paths and final phases. The obtained results represent quantitative basis for developing economic defect-induced synthesis of nanostructured materials, ductile regimes of machining, friction, and energy absorption under intense loading.

## Introduction:

Germanium (Ge) is an important semiconductor that combines a narrow band gap, high optical absorption, higher carrier mobility than silicon (Si), size-tunable photoluminescence through strong quantum confinement, and compatibility with high-dielectric-constant materials, enabling integration with current Si-based semiconductor processing technology and making it promising for optical and high-speed electronic devices. Nanocrystalline Ge, due to its unique photoluminescence, has a potential application in optoelectronics[1]. High-pressure phases of Ge could extend these ranges of properties further[1-3]. PTs between Ge phases under hydrostatic and nonhydrostatic compression and unloading are shown in Fig. 1. Indentation experiments show a similar sequences, which also depend on the shape of the indenter’s tip: pointed tips, which lead to significant local plastic strains, form metastable phases such as Ge-III[4,5], whereas spherical tips induce plastic deformation by dislocations and twinning without any phase transformation PT[6]. Ge-III is important for electronic and energy applications[7], but the existing routes give small volumes, mixed phases, or demanding conditions[8], like in Fig. 1. For example, single-phase bulk Ge-III was obtained in[7] by compressing Ge powder to 14 GPa in a large-volume multi-anvil press, holding it for 12 hours at room temperature, and decompressing it at 0.7 GPa $h^{-1}$. A similar problem exists for the single-phase Si-III, which was synthesized from Si-I at 14 GPa and 900 K, followed by pressure release over 3 days, or through a Na-Si chemical route at 9.5 GPa and 1000 K[9], or at room temperature by two compression to 13 GPa and slow-release cycles,[10] or enriched to about 95% purity by slow decompression at $5 \cdot 10^{-4}$ GPa/s from 12 GPa[11].

There is a growing interest in studying the effect of plastic straining on various PTs[3,12-15], including Ge and Si[1,3,12,13,15-23]. One of the reasons is that plastic straining may drastically reduce the PT pressure (by one to two orders of magnitude[16,24], including from 16.2 to 0.3 GPa for Si-I→Si-II PT in 100 nm particles[16]), change transformation paths, lead to new phases not achievable under hydrostatic loading, and retain metastable high-pressure phases under ambient pressure[3,12,16,24,25]. Second, many processes and processing techniques, including high-pressure torsion (HPT), friction and wear, machining, polishing, scratching, and ball milling of Ge/Si (and other materials) powders, polycrystals, and wafers, producing nanograined materials, are related to large plastic shears, which may strongly reduce the PT pressures and cause the above-mentioned effects[1,3,15,19-24,26,27]. Third, many processes in nature, like deep-focus earthquakes[28-30], the appearance of microdiamonds in the low-pressure and temperature Earth's crust[24,31,32], and the mechanochemical origin of life beyond the Earth[33,34] are related to plastic shear under pressure.

PTs produced by plastic flow are separated in[25] into a special class, coined “plastic strain-induced PTs”. Theoretical description of them was initiated in[25]; the state of the art is presented in[3]. Usual temperature-, pressure-, and stress-induced PTs predominantly nucleate at pre-existing defects (like dislocations, grain boundaries, twins, etc.) producing stress concentration. In contrast to strain-induced PTs, for stress-induced PTs, applied stresses did not reach the yield strength. Strain-induced PTs nucleate at new defects constantly produced by plastic deformation. The only defect that can reduce the PT pressure by one to two orders of magnitude is the edge dislocation pileup, generating the largest concentration of all components of the stress tensor at its tip, proportional to the number of dislocations $N$=10-100 in a pileup. Strain-induced PTs require entirely different thermodynamic and kinetic treatments and experimental characterization. The dislocation pileup-based nucleation mechanism has been confirmed by analytical[25], atomistic[35-37], nanoscale[38,39] and scale-free[40] phase-field approaches, as well as experimentally[16] for PTs from Si-I to Si-II and III, as summarized in reviews[3,13].

While numerous studies examine PTs in Ge under hydrostatic and quasi-hydrostatic loading in a diamond anvil cell (DAC) and nanoindentation, only two papers address strain-induced PTs in Ge in RDAC. The sequence Ge-I→Ge-III→Ge-II instead of the direct Ge-I→Ge-II PT is claimed in[12,18], as in Si. These conclusions were based on the electrical conductivity measurements and without in-situ X-ray diffraction (XRD) and therefore cannot be considered strictly justified. Indeed, in the only existing in-situ XRD study of Ge within a rhenium gasket in RDAC[17], Ge-III was not obtained neither during the shears by 4º in the pressure range of 2-4 GPa and at 8 GPa nor during the following unloading. Note that Ge-II obtained in these experiments underwent a reverse transformation back to Ge-I on unloading. Importantly, single-phase Si-III was obtained after treatment in RDAC within minutes of unloading from 11.6 GPa[16]. Ge-II was detected in[17] under nonhydrostatic compression at pressures as low as $2 \pm 1$ GPa, measured by gold as a pressure calibrant. For nonhydrostatic compression of Ge within a stainless-steel gasket, optical studies in[17] report the appearance of Ge-II at 4 GPa, complete PT to Ge-II above 16 GPa, and, after unloading from 20 GPa, Ge-III with a small portion of Ge-II. For nonhydrostatic compression with in-situ XRD, Ge-II was detected at 6 GPa, completed at 16 GPa, and Ge-III was reported after unloading. However, the plastic strains in[17] were neither controlled due to sliding between the sample and diamond nor quantified. We are also not aware of DAC or RDAC experiments on Ge that report the in-situ evolution of the volume fraction of phases.

HPT is used to produce nanostructured Ge and Si phases and control electronic and optical properties[1,19-23]. Since in situ studies are impossible with metallic anvils, only the final product is analyzed after unloading. Nanograined Si-III and XII phases were obtained in[19-21] after 10 anvil rotations at 24 GPa, while in our in-situ experiments in[16] they were obtained at a few GPa and after less than one rotation. After HPT at 6 GPa, the volume fractions of Si-III and Si-XII reached 0.4 and 0.15, respectively, after 100 turns, while the rest was Si-I[41]. Ge after 10 anvil rotations at 24 GPa resulted in Ge-I, Ge-III and amorphous Ge[1,22,23]. After HPT at 6 GPa, amorphous Ge is formed in [42,43], and the volume fraction of Ge-III reached 0.35 (the rest is Ge-I) after 100 turns in[44]. An alternative pathway to produce metastable phases of r8 phase of Ge and Si is a nonhydrostatic compression of amorphous phases to 7 GPa[45].

More generally, manipulating transformation paths for accessing and retaining the desired metastable high-pressure phases at relatively low pressures is the main problem in strain/defect-induced material synthesis[3]. Currently[3,12,16-18,23,24,41,44,45], pure empirical observations of the appearance of different phases under different pressure-plastic strain loading paths are reported, without quantitative characterization and corresponding theory, which would have the promise of quantitative predictions. Our vision is that the fundamental foundation of strain/defect-induced material synthesis must be based on the plastic strain-controlled and pressure-dependent kinetics of PTs. Currently, a dislocation pileup mechanism-based kinetic equation was quantified and verified experimentally for $\alpha \rightarrow \omega$ PT in Zr only[46-48]. The dislocation pileup mechanism predicts potentially simultaneous strain-induced direct-reverse PTs, but reverse PT does not occur in Zr. As our in-situ experiments will show, Ge exhibits PTs between Ge-I, II, and III, i.e., potentially 6 direct-reverse PTs, and represents the ideal material system for kinetic modeling.

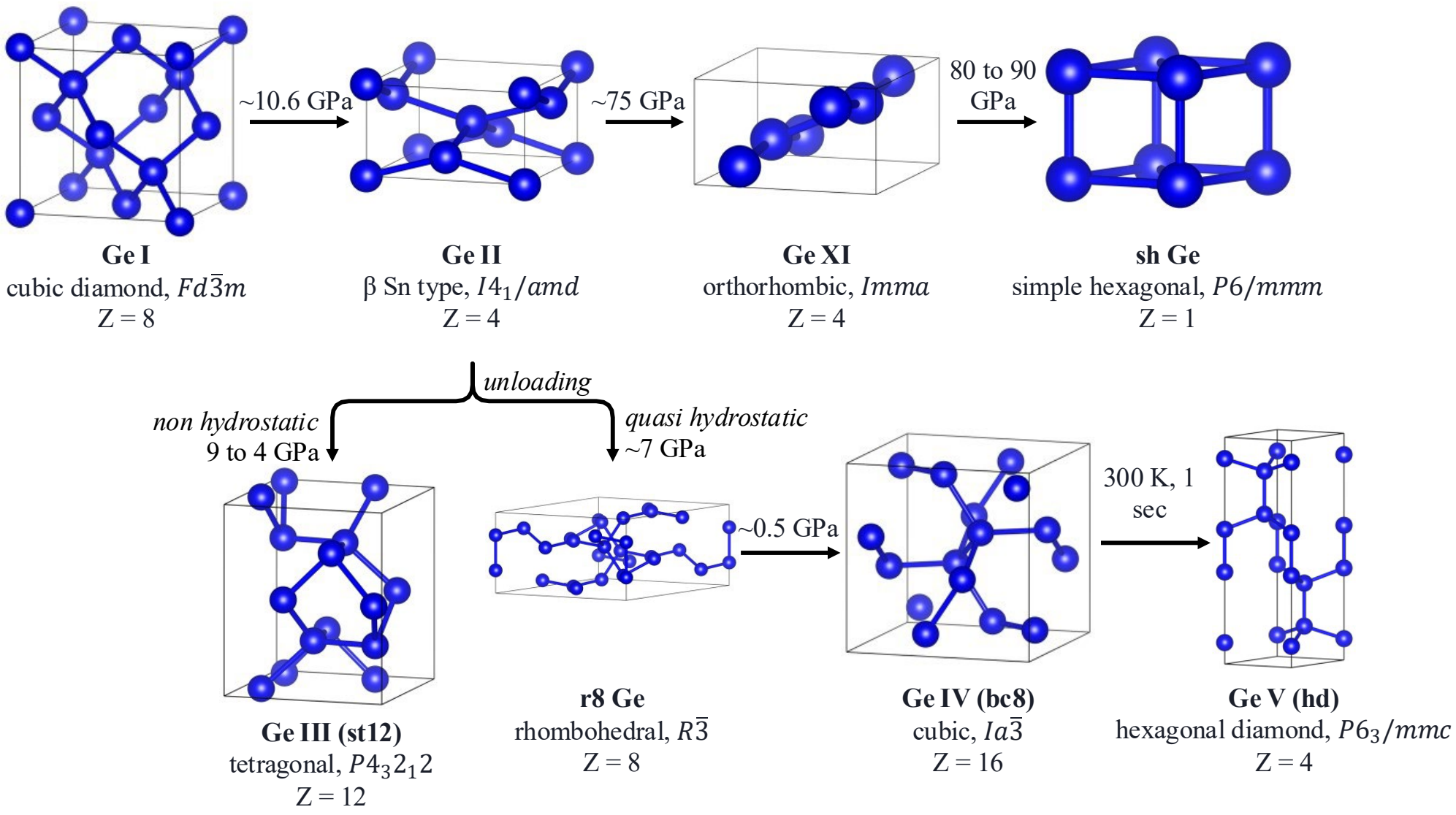

**Fig. 1. Germanium phases obtained during hydrostatic compression and unloading.** Compression (top) of semiconducting diamond cubic Ge-I produces metallic Ge-II, Ge-XI, and simple hexagonal Ge. Upon pressure release, Ge forms several metastable phases depending on the degree of hydrostaticity and the unloading rate, starting from 15-18 GPa and Ge-II[3,8,49-51]. According to[8], starting from 15-18 GPa and Ge-II, under quasi-hydrostatic conditions, Ge transforms through r8 to Ge-IV and residual r8 (the faster the unloading, the more r8) or, for slow unloading, to Ge-IV and hd Ge-V, followed by PT to pure Ge-V within seconds. Under nonhydrostatic unloading from 15-18 GPa, Ge-II transforms to st12 Ge-III. Arrows show approximate transition pressures; Z is the number of atoms per unit cell. Data from refs.

Here, we advanced experimental methodology to be able to quantitatively study kinetics of strain-induced mutliphase PTs in RDAC. We utilized rough anvils[30,60,66] to eliminate sliding between sample and anvil[67] and in situ measured pressure in phases, volume fraction of phases, and sample thickness, which allowed us to determine plastic strain and quantitatively characterize multiphase strain-induced PTs between Ge-I, Ge-II, and Ge-III. Since this is insufficient for understanding, description, and interpretation of 6 possible direct-reverse- PTs between these three phases, strain-controlled kinetic model for the 6 PTs is developed, which perfectly describes experiments and uncover complex, hidden from direct measurements processes. Various important phenomena are revealed, including: (a) Pressure in Ge-II nuclei is 7.6 GPa higher in the parent Ge-I (despite 18% volume reduction) and pressure in Ge-III that appear during as reverse PT from Ge-II is 3.3 GPa lower than in Ge-II (despite 9.2% volume increase), both confirming nucleation at a strong stress concentrator at the tip of a dislocation pileup, in the region of compressive and tensile stresses, respectively. (b) All six threshold pressures for each PT is determined, some of which are essentially different than followed from experiments, and sequence and rate of all PTs are found. (c) Multiple simultaneous direct-reverse and even cyclic Ge-I→Ge-II→Ge-III→Ge-I PTs with small net results are revealed. (d) Equation for TRIP rate for multiphase PTs is suggested, and each of the above hidden direct-reverse and cyclic PTs strongly contributes to it, which in turn promotes PTs, providing positive mechanochemical feedback. (e) Found steady volume fraction of Ge-III $c_{s3}$ versus pressure exhibits surprising Ge-III-free pressure gap with small and large amount of Ge-III for smaller and larger pressures, respectively. However, at some pressures, at small plastic strain, $c_3$ reaches 0.7, which is much larger than the steady $c_{s3} = 0.25$. Therefore, traditional wisdom, the larger the plastic strain the better, is not supported; plastic strain must be optimal. (f) Ge-II and Ge-III are detected in experiment at 1.5 and 4.7 GPa, respectively. Under hydrostatic loading, Ge-II appears at 10.6 GPa and Ge-III does not appear at all; Ge-III also was not previously found with in situ XRD in RDAC during compression shear. Modeling reveals that small amount of both Ge-II and Ge-III can already appear above 1.17 GPa, localizing at the tip of dislocation pileups and producing complexions, which may change mechanical and electronic properties. (g) After strain-induced Ge-III and, at high pressures, Ge-II, unloading results in a single-phase Ge-III, suggesting economic route for strain/defect-induced synthesis of pure Ge-III. (h) Surprisingly, pressure in Ge-II in the multiphase region oscillates in the range 8.4-9.3 GPa while applied pressure increases from 1.5 to 8.4 GPa. Obtained results open the field of combined experimental/theoretical studies of strain-induced multiphase PTs. They allow prediction of how to manipulate loading path for the desired transformation paths and final phases and represent quantitative basis for developing economic defect-induced synthesis of nanostructured materials, ductile regimes of machining, and friction.

## Experimental Results

We performed the in situ XRD experiments on polycrystalline Ge powder under non-hydrostatic compression and torsion in an RDAC, up to a maximum pressure of 13.2 GPa at the sample center ($r = 0$) (Fig. 2). At ambient pressure, all reflections are indexed to cubic diamond Ge-I ($Fd\bar{3}m$) (Fig. 2a). Two weak additional peaks, marked by asterisks in Fig. 2a,c, appear near the $(111)_I$ and $(220)_I$ reflections of Ge-I. They are assigned to the (101) and (201) reflections of $GeO_2$, most likely formed by surface oxidation of the powder during sample loading[52,53]. These peaks vanish upon compression and do not affect our experimental results. During non-hydrostatic compression, plastic straining strongly broadens the diffraction peaks of diamond cubic Ge-I because of pressure gradients, heterogeneous elastic strains, grain refinement, and dislocation accumulation. Additional peaks at around $2\theta = 7.95°$, $8.23°$, and $11.26°$ mark the onset of the Ge-I → Ge-II (β Sn, $I4_1/amd$) transformation[54,55] at only 1.9 GPa at the sample center ($r = 0$ μm) and 1.5 GPa at $r = 70$ μm (Fig. 2). These pressures are about 5.6 and 7 times lower than the quasihydrostatic Ge-I to Ge-II transformation pressure of 10.6 GPa[54]. The diffraction peaks corresponding to the Ge-II phase are indexed in Fig. 2b. Remarkably, the pressures in Ge-II are 9.3 and 9.1 GPa, whereas those in the parent Ge-I are only 1.9 and 1.5 GPa at the sample center and $r = 70$ μm, respectively. These pressure differences of 7.4 to 7.6 GPa show a strong local stress concentration at the nucleation sites. The local pressure in the newly formed Ge-II phase is close to the hydrostatic transformation pressure, which is consistent with the nucleation at the tips of dislocation pileups, as discussed in the kinetics section. The volume fraction of Ge-II increases to $c_2 = 0.118$ at an average pressure of 6.1 GPa at the center, and to 0.022 at 4.4 GPa at $r = 70$ μm. At this stage, a first anvil rotation of $\varphi_1 = 20°$ produces Ge-III at both positions (Fig. 2a,c). The most intense XRD peaks of Ge-III are indexed in Fig. 2d. After this rotation, $c_2 = 0.102$ and $c_3 = 0.235$ at the center (average pressure 6.5 GPa), and $c_2 = 0.026$ and $c_3 = 0.031$ at $r = 70$ μm (average pressure 4.7 GPa). The pressures in Ge-I, Ge-II and Ge-III phases are 6.1, 9.4 and 6.3 GPa at the center, and 4.5, 8.8 and 5.7 GPa at $r = 70$ μm. Thus, Ge-III forms under plastic compression at a much lower pressure than in Ge-II. This is the first in situ observation of Ge-III formation under torsion, since under hydrostatic loading Ge-III appears only on slow unloading[7]. Two further rotations of 20° each (total $\varphi_3 = 60°$) reduce $c_2$ at the center from 0.102 to 0.045, while $c_3$ rises slightly from 0.235 to 0.252. At $r = 70$ μm, $c_2$ stays almost constant, but $c_3$ jumps from 0.031 to 0.141. Since the plastic strain is larger away from the center, this jump shows that the formation of Ge-III is driven by plastic strain in this pressure range. At the onset of Ge-III formation at $r = 0$ and 70 µm, respectively, the pressure difference between Ge-II and Ge-III is 3.1 GPa, and that between Ge-III and Ge-I is 0.2 to 1.2 GPa, both are significantly smaller than those between Ge-I and Ge-II at the onset of Ge-II formation. The simultaneous rise and fall of different phase fractions indicate that direct and reverse transformations occur simultaneously. After twisting by $\varphi_3$, the average pressures are 5.0 and 5.3 GPa, and the pressures in Ge-I, Ge-II and Ge-III are 4.4, 9.8, and 5.9 GPa at the center, and 5.1, 8.5, and 6.1 GPa at $r = 70$ µm. The sample was then compressed to average pressures of 7.1 and 6.8 GPa at $r = 0$ and 70 µm, and rotated by a further $\varphi_5 = 40°$ in two steps of 20°. After the rotation by $\varphi_5$, Ge-III becomes the main phase, with $c_3 = 0.604$ and 0.768 and $c_2 = 0.294$ and 0.068 at $r = 0$ and 70 µm. After further compression to 9.4 and 8.4 GPa and a further rotation by $\varphi_6 = 20°$, the center becomes pure Ge-II, while at $r = 70$ µm $c_2 \approx 0.99$ with less than 0.01 Ge-III. A final compression to 12.4 GPa (at the center) and a rotation of $\varphi_7 = 20°$ give pure Ge-II at both sample positions, at 13.2 GPa (center) and 11.4 GPa ($r = 70$ µm). Once single-phase Ge-II forms, its diffraction peaks become sharper, because the internal stresses generated by the coexistence of three phases with large transformation strains are relaxed[3,56]. Moreover, the mechanically weaker metallic Ge-II, which sustains less elastic strain[57], may undergo dynamic recovery and recrystallization under torsion[58,59], leading to a reduction in microstrain and an increase in crystallite size[46,60]. After fast unloading, the sample transforms completely to Ge-III. Under quasi-hydrostatic conditions, fast unloading instead gives r8 and bc8 Ge. After plastic compression and small torsion in[8], single-phase Ge-III was obtained after unloading from 15-18 GPa. Therefore, obtaining pure Ge-III after unloading from 11.4 GPa is much more economical than in[8] and in[7], shows industrial potential, and can potentially be further reduced.

From the crystallographic point of view, the space group of Ge-II ($I4_1/amd$) is a maximal subgroup of Ge-I ($Fd\bar{3}m$), so Ge-I and Ge-II are linked by a tetragonal distortion with three orientation variants. Ge-III ($P4_32_12$) has 12 atoms in its primitive cell, compared with 2 for Ge-I and Ge-II, and is linked to both only through intermediate subgroups. The Ge-I ↔ Ge-III and Ge-II ↔ Ge-III transformations are therefore reconstructive[8,61,62]. Thus, all six direct and reverse transformations are crystallographically allowed, but symmetry alone cannot tell which of them occur during plastic straining. This requires the kinetic analysis presented later in this paper.

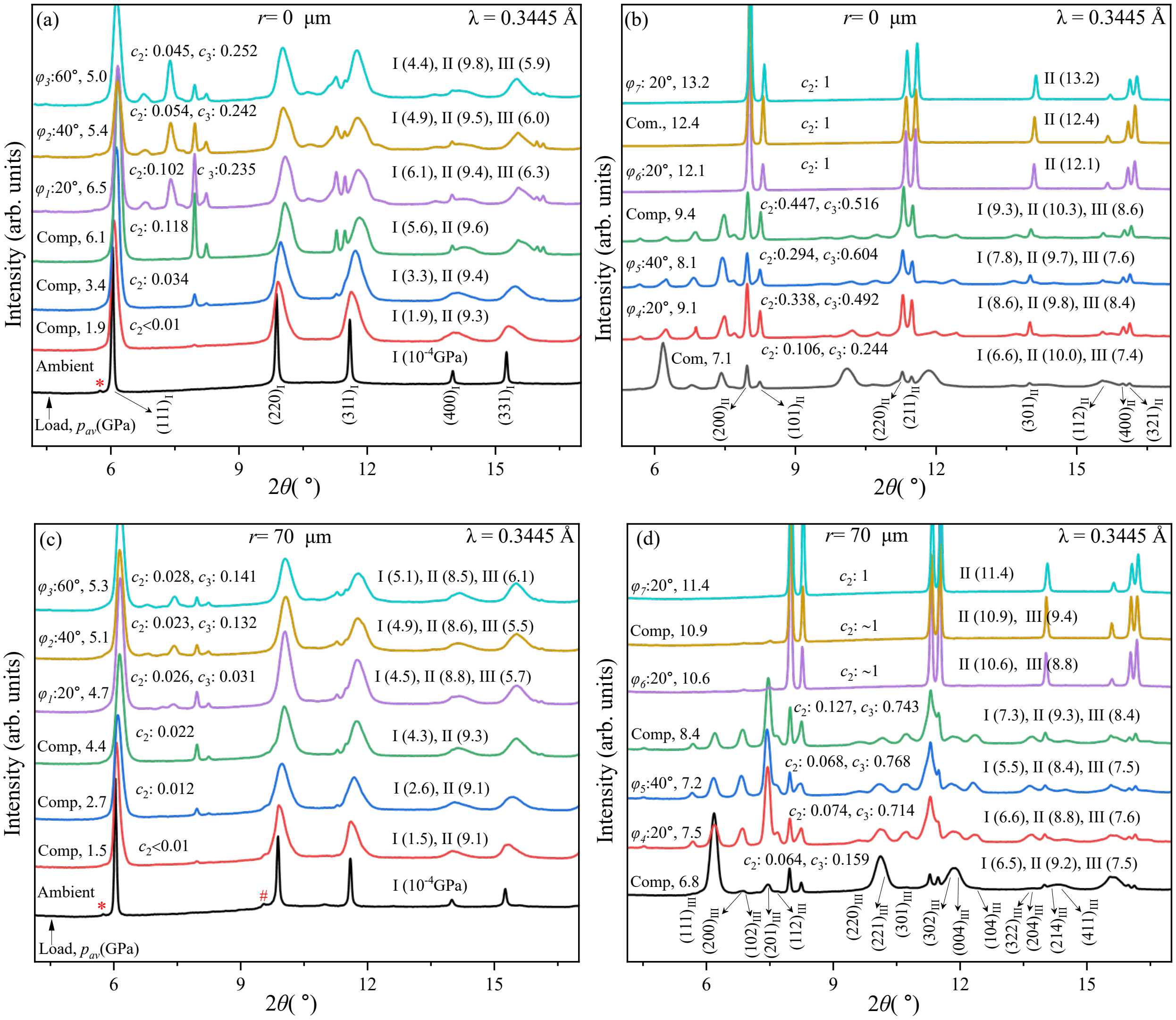

**Fig. 2. XRD patterns of polycrystalline germanium for different stages of compression and torsion in RDAC.** XRD patterns collected at selected pressures after compression and torsion in a RDAC. **a, b,** XRD patterns at the sample center ($r = 0$ μm). **c, d,** XRD patterns at a radial distance of $r = 70$ μm from the sample center. Weak diffraction peaks corresponding to $GeO_2$ observed in the XRD patterns at ambient pressure are marked with asterisks (*). The Miller indices (*hkl*) of the prominent peaks of Ge-I, Ge-II and Ge-III are indicated below the corresponding peaks in the panels **a, b and d,** respectively. The left column of each panel shows the stage of compression or torsion, with the total rotation angle ($φ_n$) after the $n^{th}$ rotation step and the average pressure. All torsion steps used an anvil rotation speed of 1 RPH. The middle column shows the volume fractions of Ge-II and Ge-III, and the right column shows the pressure in each phase.

**TABLE I**. Average pressure, pressure in each phase, accumulated plastic strain ($q$), volume fraction of three phases at r = 0 µm after compression and torsion in RDAC. Loading steps are listed in the order they were performed in the beamline, and shear steps are labelled by the diamond anvil rotation angle. Symbol nd denotes the phase that was not detected.

| Loading step | Average pressure (GPa) | Pressure in each phase (GPa) | | | Thickness (µm) | Accumulated plastic strain, $q$ | Volume fraction | | |
| --- | --- | --- | --- | --- | --- | --- | --- | --- | --- |
| | | Ge-I | Ge-II | Ge-III | | | Ge-I | Ge-II | Ge-III |
| Compression | 0.0 | 0.0 | nd | nd | 146 | 0.00 | 1.00 | 0.00 | 0.00 |
| Compression | 0.1 | 0.1 | nd | nd | 137 | 0.06 | 1.00 | 0.00 | 0.00 |
| Compression | 0.3 | 0.3 | nd | nd | 126 | 0.15 | 1.00 | 0.00 | 0.00 |
| Compression | 1.4 | 1.4 | nd | nd | 105 | 0.33 | 1.00 | 0.00 | 0.00 |
| Compression | 1.9 | 1.9 | 9.3 | nd | 98 | 0.40 | >0.99 | <0.01 | 0.00 |
| Compression | 3.5 | 3.3 | 9.4 | nd | 83 | 0.56 | 0.97 | 0.03 | 0.00 |
| Compression | 6.1 | 5.6 | 9.6 | nd | 68 | 0.76 | 0.88 | 0.12 | 0.00 |
| After 20° shear | 6.5 | 6.1 | 9.4 | 6.3 | 64 | 0.82 | 0.66 | 0.10 | 0.24 |
| After 40° shear | 5.4 | 4.9 | 9.5 | 6.0 | 63 | 0.84 | 0.70 | 0.06 | 0.24 |
| After 60° shear | 5.0 | 4.4 | 9.8 | 5.9 | 62 | 0.86 | 0.70 | 0.05 | 0.25 |
| Compression | 5.8 | 5.2 | 10.0 | 6.5 | 59 | 0.90 | 0.66 | 0.06 | 0.28 |
| Compression | 7.1 | 6.6 | 10.0 | 7.4 | 53 | 1.00 | 0.65 | 0.11 | 0.24 |
| After 20° shear | 9.1 | 8.6 | 9.8 | 8.4 | 42 | 1.25 | 0.17 | 0.34 | 0.49 |
| After 40° shear | 8.1 | 7.8 | 9.7 | 7.6 | 41 | 1.27 | 0.10 | 0.30 | 0.60 |
| Compression | 8.6 | 7.9 | 10.1 | 8.0 | 39 | 1.32 | 0.11 | 0.30 | 0.59 |
| Compression | 9.4 | 9.3 | 10.3 | 8.6 | 37 | 1.37 | 0.04 | 0.45 | 0.51 |
| After 20° shear | 12.1 | nd | 12.1 | nd | 30 | 1.58 | 0.00 | 1.00 | 0.00 |
| Compression | 12.4 | nd | 12.4 | nd | 29 | 1.62 | 0.00 | 1.00 | 0.00 |
| After 20° shear | 13.2 | nd | 13.2 | nd | 27 | 1.69 | 0.00 | 1.00 | 0.00 |

**TABLE II**. Average pressure, pressure in each phase, accumulated plastic strain ($q$), volume fraction of three phases at r = 70 μm after compression and torsion in RDAC. Loading steps are listed in the order they were performed in the beamline, and shear steps are labelled by the diamond anvil rotation angle. The accumulated plastic strain includes contributions from both compression and shear. Symbol nd denotes the phase that was not detected.

| Loading step | Average pressure (GPa) | Pressure in each phase (GPa) | | | Accumulated plastic strain, $q$ | Volume fraction | | |
|---|---|---|---|---|---|---|---|---|
| | | Ge-I | Ge-II | Ge-III | | Ge-I | Ge-II | Ge-III |
| Compression | 0 | 0 | nd | nd | 0.00 | 1.00 | 0.00 | 0.00 |
| Compression | 0.1 | 0.1 | nd | nd | 0.15 | 1.00 | 0.00 | 0.00 |
| Compression | 1.1 | 1.1 | nd | nd | 0.33 | 1.00 | 0.00 | 0.00 |
| Compression | 1.5 | 1.5 | 9.1 | nd | 0.40 | >0.99 | <0.01 | 0.00 |
| Compression | 2.7 | 2.6 | 9.1 | nd | 0.56 | 0.99 | 0.01 | 0.00 |
| Compression | 4.4 | 4.3 | 9.3 | nd | 0.76 | 0.98 | 0.02 | 0.00 |
| After 20° shear | 4.7 | 4.5 | 8.8 | 5.7 | 0.99 | 0.94 | 0.03 | 0.03 |
| After 40° shear | 5.1 | 4.9 | 8.6 | 5.5 | 1.22 | 0.84 | 0.03 | 0.13 |
| After 60° shear | 5.3 | 5.1 | 8.5 | 6.1 | 1.44 | 0.83 | 0.03 | 0.14 |
| Compression | 5.9 | 5.5 | 8.9 | 7.0 | 1.51 | 0.80 | 0.04 | 0.16 |
| Compression | 6.8 | 6.5 | 9.2 | 7.5 | 1.60 | 0.78 | 0.06 | 0.16 |
| After 20° shear | 7.5 | 6.6 | 8.8 | 7.6 | 1.98 | 0.21 | 0.07 | 0.72 |
| After 40° shear | 7.2 | 5.5 | 8.4 | 7.5 | 2.32 | 0.16 | 0.07 | 0.77 |
| Compression | 7.8 | 6.4 | 9.1 | 7.9 | 2.37 | 0.15 | 0.10 | 0.75 |
| Compression | 8.4 | 7.3 | 9.3 | 8.4 | 2.43 | 0.13 | 0.13 | 0.74 |
| After 20° shear | 10.6 | nd | 10.6 | 8.8 | 2.90 | 0.00 | >0.99 | <0.01 |
| Compression | 10.9 | nd | 10.9 | 9.4 | 2.94 | 0.00 | >0.99 | <0.01 |
| After 20° shear | 11.4 | nd | 11.4 | nd | 3.45 | 0.00 | 1.00 | 0.00 |

Fig. 3 shows the evolution of the volume fractions of Ge-I, Ge-II and Ge-III versus average pressure ($p_{av}$) and accumulated plastic strain ($q$) at $r = 0$ and 70 μm. Unlike for hydrostatic loading, where Ge-III forms only on decompression, Ge-III appears under load after the first rotation ($\varphi_1$), at an average pressure of 6.5 GPa at the center and 4.7 GPa at $r = 70$ μm, and coexists with Ge-I and Ge-II. Between about 5 and 9 GPa, Ge-III is the main high-pressure phase, reaching $c_3 = 0.604$ at the center and 0.768 at $r = 70$ μm, where the accumulated plastic strain is larger. Above 10 GPa, both Ge-I and Ge-III transform completely to Ge-II. The non-monotonic changes in phase fractions during some rotations show that direct and reverse transformations occur simultaneously, so a single transformation path cannot describe the evolution of the three phases. Fig. 4 present complex loading paths for averaged pressure $p_{av}$ and pressure in phases $p_i$ for $r$=70 μm.

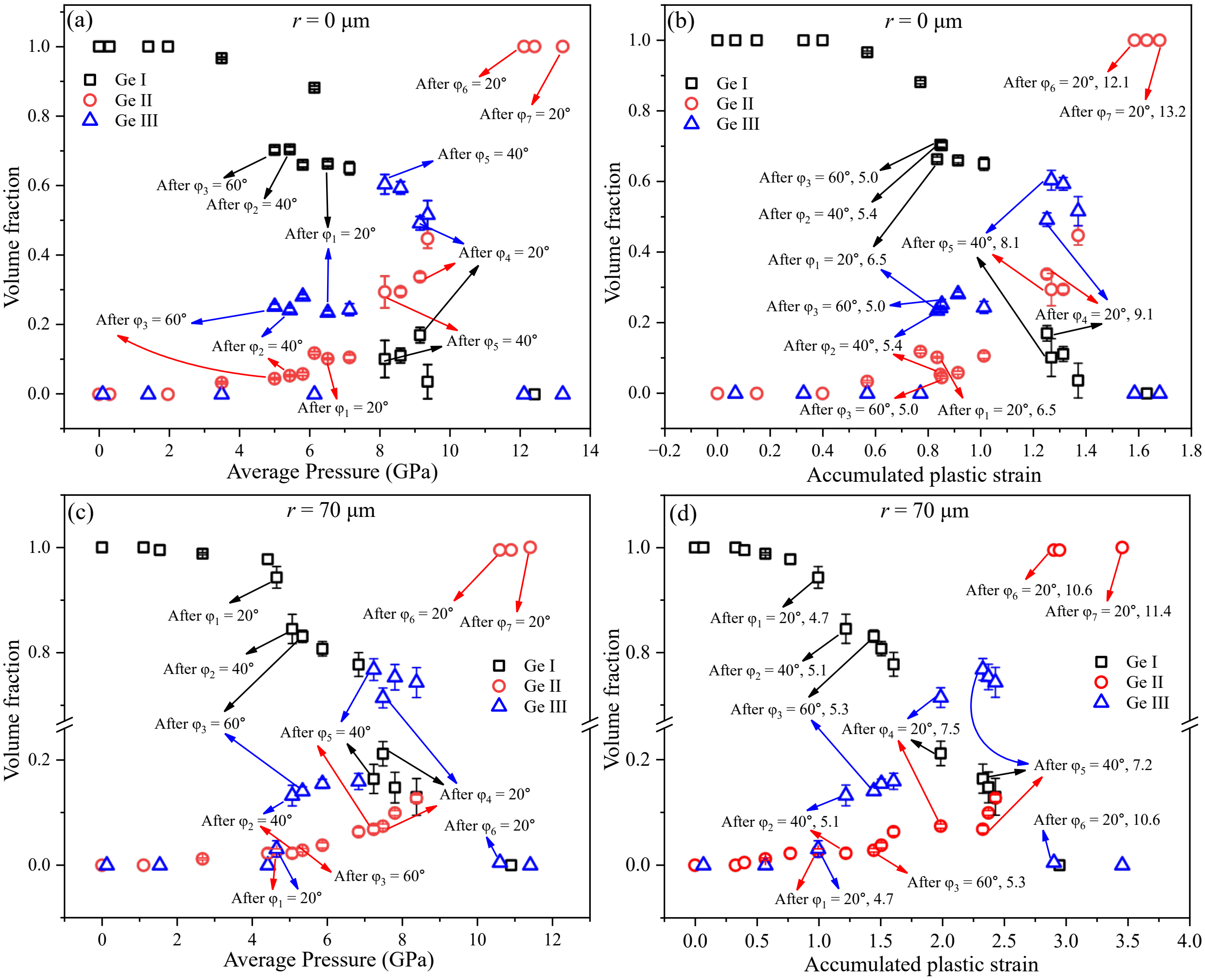

**Fig. 3. Evolution of phase volume fractions versus average pressure and accumulated plastic strain. a, c,** Volume fractions of Ge-I, Ge-II, and Ge-III as a function of average pressure at r = 0 μm and 70 μm, respectively. **b, d,** Volume fractions of the three phases as a function of accumulated plastic strain at r = 0 μm and 70 μm, respectively. In each label, $φ_n$ is the total anvil rotation angle at the current load after the $n^{th}$ rotation step (each step is 20°), and the number after the comma in panels **b** and **d** is the average pressure in the sample in GPa; for example, “After $φ_2$ = 40°, 5.4” marks data collected after the second rotation step, when the total rotation reached 40°, at an average pressure of 5.4 GPa.

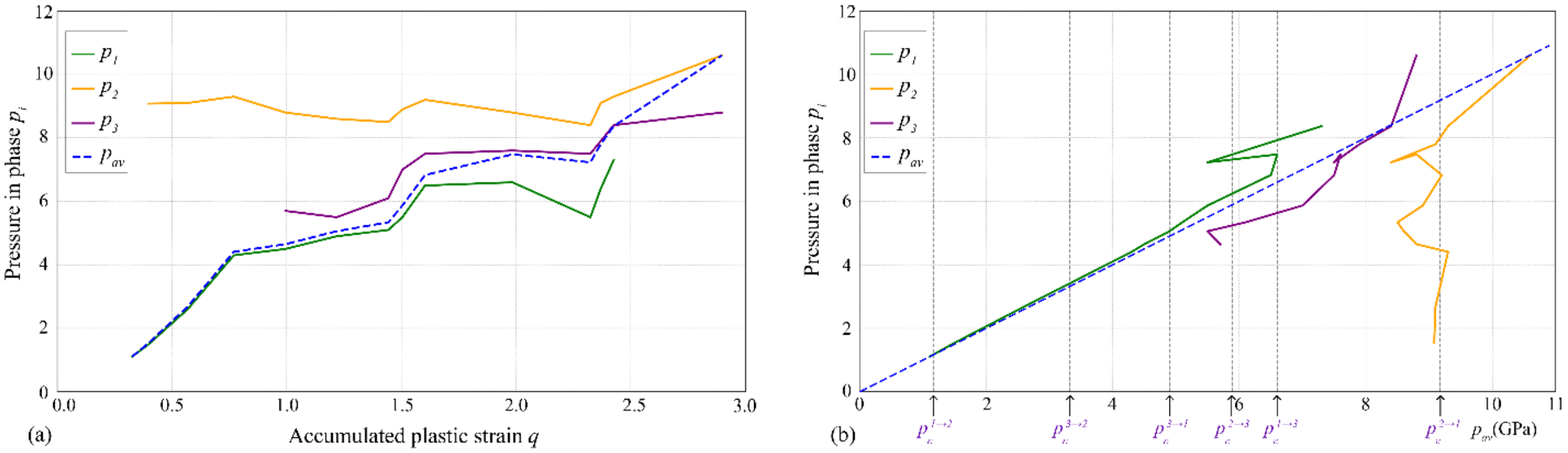

**Fig. 4. Experimental loading paths for averaged pressure $p_{av}$ and pressure in phases $p_i$ for *r*=70 μm**. (a) Versus accumulated plastic strain $q$. (b) Versus averaged pressure $p_{av}$. Remarkably, pressure $p_2$ in the multiphase region oscillates in the range 8.4-9.3 GPa while applied pressure increases from 1.5 to 8.4 GPa and jumps to the applied pressure $p_{av}$ after PT to Ge-II is completed. Pressures in the dominant phases, $p_1$ for $c_1 \geq 0.78$ and $p_3$ for $c_3 \geq 0.72$, are very close to $p_{av}$. Reduction $p_{av}$ and $p_i$ occurs during torsion at constant force.

## Kinetics for multiphase strain-induced PTs

The dislocation pileup nucleation mechanism was scaled up in the form of strain-controlled and pressure-dependent kinetics of PTs between two phases[25,63] and $n$ phases[64]. Since the edge dislocation pileup tip generates both compressive and tensile stresses of the same magnitude, it simultaneously promotes direct and reverse PTs in different regions. Simplified kinetics for all 6 PTs between 3 Ge phases 1 (Ge-I), 2 (Ge-II), and 3 (Ge-III) can be presented as

$$\frac{dc_{1\to2}}{dq} = k_{12}c_1\langle p_{av} - p_\varepsilon^{1\to2}\rangle_+ = A\,c_1; \qquad \frac{dc_{2\to1}}{dq} = k_{21}c_2\langle p_\varepsilon^{2\to1} - p_{av}\rangle_+ = Bc_2;$$

$$\frac{dc_{1\to3}}{dq} = k_{13}c_1\langle p_{av} - p_\varepsilon^{1\to3}\rangle_+ = Ec_1; \qquad \frac{dc_{3\to1}}{dq} = k_{31}c_3\langle p_\varepsilon^{3\to1} - p_{av}\rangle_+ = Dc_3;$$

$$\frac{dc_{3\to2}}{dq} = k_{32}c_3\langle p_{av} - p_\varepsilon^{3\to2}\rangle_+ = Fc_3; \qquad \frac{dc_{2\to3}}{dq} = k_{23}c_2\langle p_\varepsilon^{2\to3} - p_{av}\rangle_+ = Cc_2. \qquad (1)$$

$$\frac{dc_2}{dq} = \frac{dc_{1\to2}}{dq} + \frac{dc_{3\to2}}{dq} - \frac{dc_{2\to1}}{dq} - \frac{dc_{2\to3}}{dq}; \qquad \frac{dc_3}{dq} = \frac{dc_{1\to3}}{dq} + \frac{dc_{2\to3}}{dq} - \frac{dc_{3\to1}}{dq} - \frac{dc_{3\to2}}{dq}. \qquad (2)$$

Here, $c_{i\to j}$ is the volume fraction of phase j transformed from phase i; $p_\varepsilon^{i\to j}$ is either the minimum pressure for direct PT from the low- to high-pressure phase or the maximum pressure for the reverse strain-induced PTs from the high- to low-pressure phase; $\langle x\rangle_+ = xH(x) = \max(0, x)$, where the Heaviside unit step function $H$ ($H(x) = 1$ for $x \geq 0$; $H(x) = 0$ for $x < 0$) incorporates the PT criteria in the kinetic equations, i.e., it guarantees that the direct PT occurs for $p_{av} > p_\varepsilon^{i\to j}$ only and the reverse PT takes place for $p_{av} < p_{\varepsilon}^{j \to i}$ only; $k_{ij}$ are the kinetic coefficients; $q$ is the accumulated plastic strain; designations A-F are clear from Eq. (1). Eq. (2) collects all direct and reverse PTs involving phases 2 and 3, respectively; $c_1 = 1 - c_2 - c_3$. The above equations are independent of time; plastic strain $q$ is the time-like parameter. The original equations in[64] include the ratio of the yield strengths of the phases and nonlinear dependence on $c_i$ and $p_{av} - p_{\varepsilon}^{i \to j}$, which gives much more flexibility to fit experiments. The fitting of kinetics of a single strain-induced α→ω transformation in Zr to experiments in[47,48] required using a more general dependence on $c$ and a linear reduction of $p_{\varepsilon}^{\alpha \to \omega}$ with $q$. Here, we use the simplest version of kinetic equations with 6 transformation thresholds and 6 kinetic coefficients.

The stationary solution of Eq. (2), i.e., $\frac{dc_2}{dq} = \frac{dc_3}{dq} = 0$, is

$$c_{s1} = \frac{B(D+F)+CD}{\Delta}; \qquad c_{s2} = \frac{A(D+F)+EF}{\Delta}; \qquad c_{s3} = \frac{E(B+C)+AC}{\Delta}; \tag{3}$$

$$\Delta = (A + B + C)(E + D + F) - (A - F)(E - C).$$

Independently, since we also know from the experiments not only $p_{av}$ but also local $p_i$ in each phase, we can generalize Eqs. (1) in the simplest form as

$$\frac{dc_{1 \to 2}}{dq} = k_{12} c_1 \langle p_1 - p_{\varepsilon,l}^{1 \to 2} \rangle_+; \qquad \frac{dc_{2 \to 1}}{dq} = k_{21} c_2 \langle p_{\varepsilon,l}^{2 \to 1} - p_2 \rangle_+;$$

$$\frac{dc_{1 \to 3}}{dq} = k_{13} c_1 \langle p_1 - p_{\varepsilon,l}^{1 \to 3} \rangle_+; \qquad \frac{dc_{3 \to 1}}{dq} = k_{31} c_3 \langle p_{\varepsilon,l}^{3 \to 1} - p_3 \rangle_+;$$

$$\frac{dc_{3 \to 2}}{dq} = k_{32} c_3 \langle p_3 - p_{\varepsilon,l}^{3 \to 2} \rangle_+; \qquad \frac{dc_{2 \to 3}}{dq} = k_{23} c_2 \langle p_{\varepsilon,l}^{2 \to 3} - p_2 \rangle_+ , \tag{4}$$

where $p_{\varepsilon,l}^{i \to j}$ are the same threshold pressures but described in terms of local pressures of the parent phase. Note that using pressure in the parent phase as the driver for the PT from this phase is a strong assumption, because it could be a semi-sum (or more general combination) of pressures in the parent and products phases. Despite the description in terms of local pressures is more physical, one cannot say that it is more precise due to the above reason. Also, since there is no physical model connecting $p_i$ with $p_{av}$ for all possible loading $p_{av} - q$ paths, the obtained kinetic model can be used only for the cases for which pressures in phases are known from the experiments. In contrast, the kinetic model utilizing $p_{av}$, after calibration, can be used for various loading $p_{av} - q$ paths, finding steady volume fractions $c_{si}(p_{av})$ from Eq. (3), and for FEM modeling of deformation-PT processes in the sample in DAC and RDAC, like in[3,47,48]

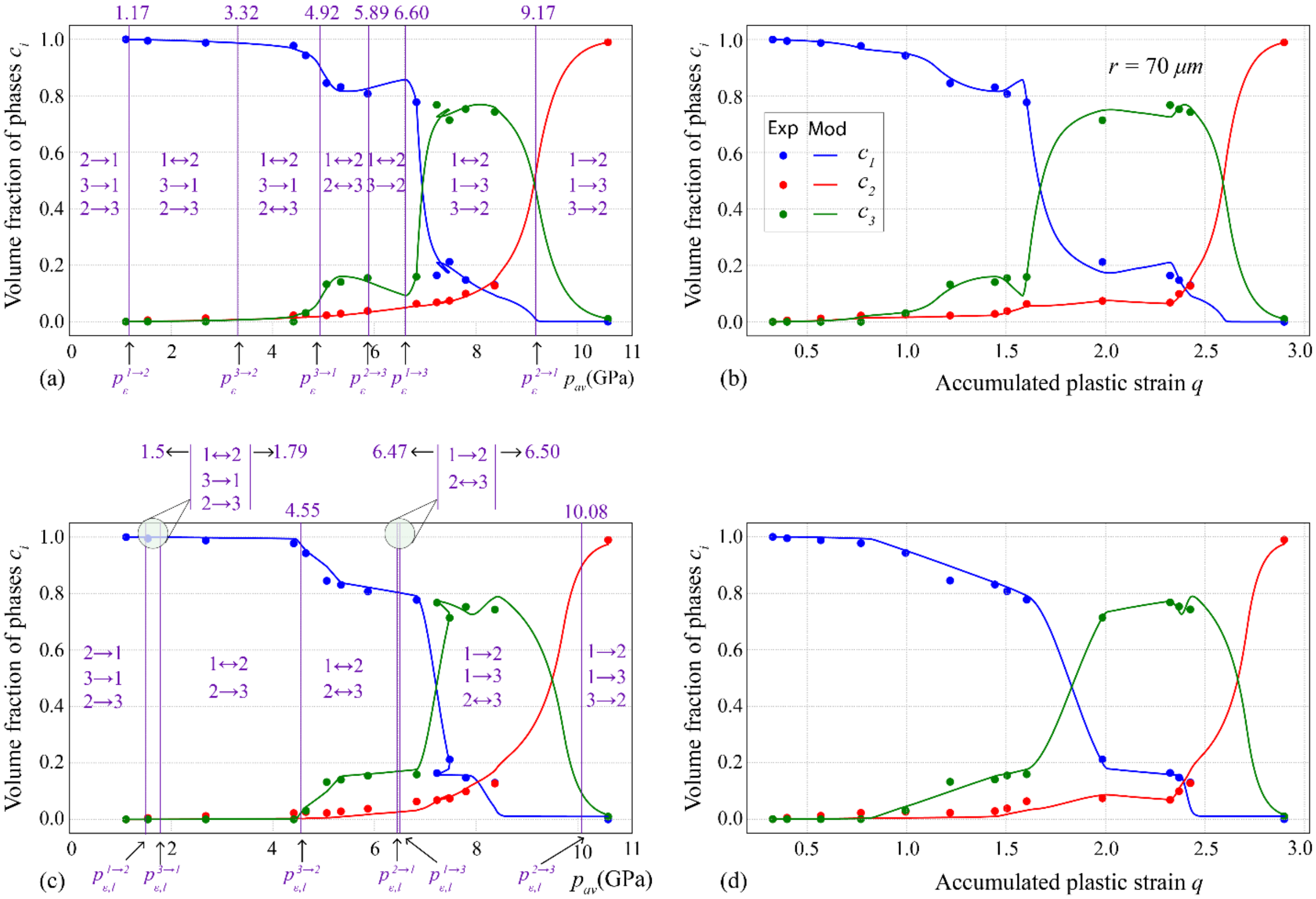

**Fig. 5. Comparison of experimental kinetics of strain-induced PTs between Ge-I, Ge-II, and Ge-III and results of modeling based on Eqs. (1), (2), and (4) for $r$=70 μm.** (a) and (b) are in terms of the averaged pressure $p_{av}$ versus $p_{av}$ and $q$, respectively. (c) and (d) are the same but in terms of local pressures in phases $p_i$. In (a), symbols for the threshold pressures and corresponding values are shown below and above the picture, respectively. They are connected by the purple lines, between which all possible PTs are shown, provided that each parent phase exists.

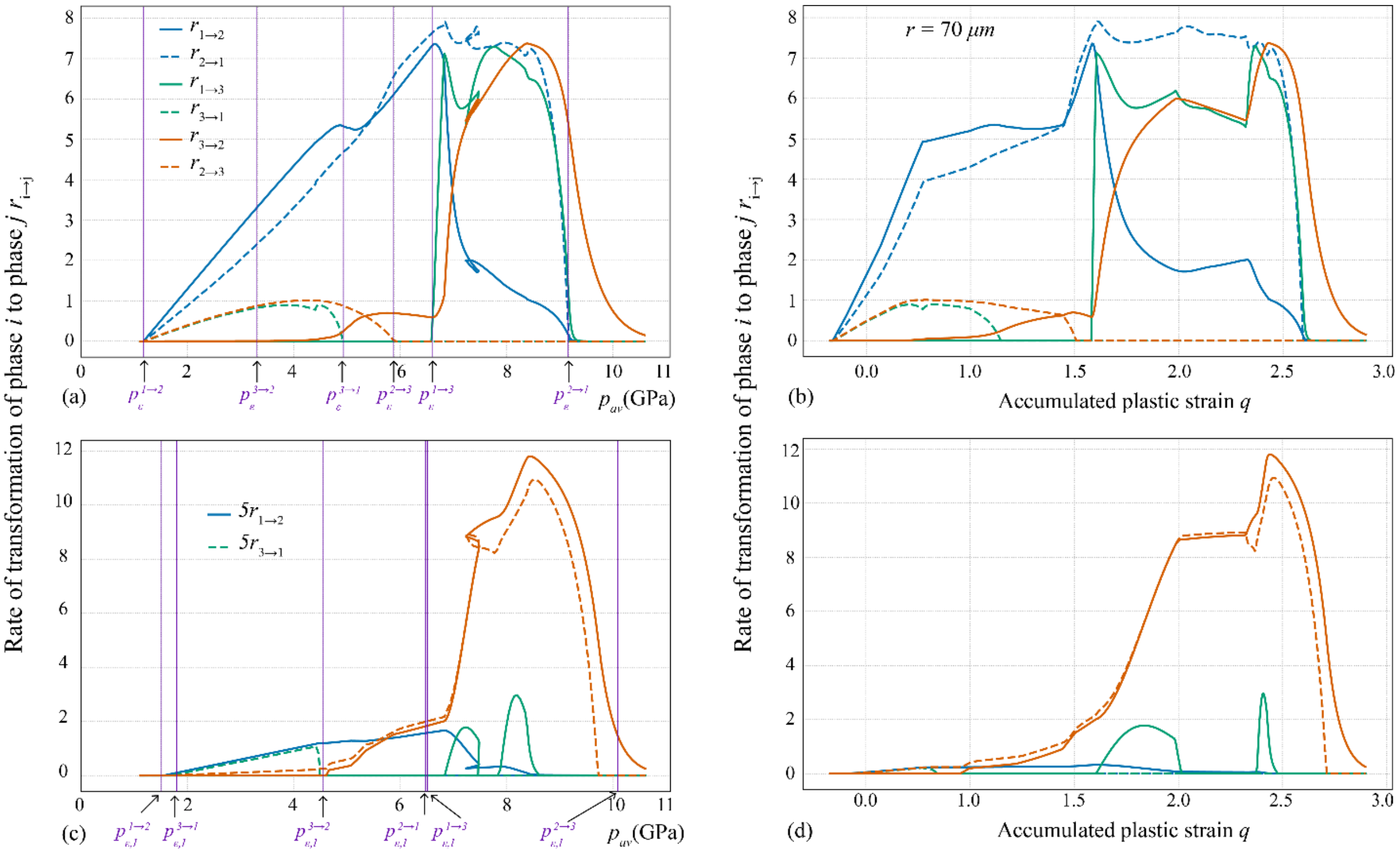

**Fig. 6. Calculated rates of transformations from phase $i$ to $j$ using Eqs. (1) and (4) for $r$=70 μm**. (a) and (b) are in terms of the averaged pressure $p_{av}$ versus $p_{av}$ and $q$, respectively. (c) and (d) are the same as in (a) and (b) but in terms of local pressures in phases $p_i$.

Kinetic Eqs. (1), (2), and (4) were integrated along the experimentally determined $p_{av} - q$ and $p_i - q$ paths (Fig. 4a), respectively, and all material parameters were determined by minimizing $Loss = \sum_{i=1}^{N} \left(c_{2i} - c_{2i}^{exp}\right)^2 + \left(c_{3i} - c_{3i}^{exp}\right)^2 \to min$, for $r$=70 μm, where all experimental points are enumerated from 1 to $N$. The obtained kinetic parameters are collected in Table III.

**Table III.** Kinetic coefficients and threshold pressures in kinetic equations for $r$=70 μm.

| | Units - $GPa^{-1}$ | | | | | | Units - GPa | | | | | |
|---|---|---|---|---|---|---|---|---|---|---|---|---|
| | $k_{12}$ | $k_{13}$ | $k_{32}$ | $k_{21}$ | $k_{31}$ | $k_{23}$ | $p_{\varepsilon}^{1 \to 2}$ | $p_{\varepsilon}^{1 \to 3}$ | $p_{\varepsilon}^{3 \to 2}$ | $p_{\varepsilon}^{2 \to 1}$ | $p_{\varepsilon}^{3 \to 1}$ | $p_{\varepsilon}^{2 \to 3}$ |
| Averaged | 1.57 | 40.16 | 1.92 | 60.01 | 85.58 | 49.56 | 1.17 | 6.60 | 3.32 | 9.17 | 4.92 | 5.89 |
| Local | 0.08 | 64.20 | 3.87 | -- | -- | 76.85 | 1.50 | 6.50 | 4.55 | $\leq 8.4$ | $\leq 5.5$ | 10.08 |

Comparison of calculated kinetics with experiments is presented in Fig. 5. The model amazingly well describes experimental kinetics in terms of $p_{av}$, $p_i$, and $q$, with very small $Loss$=0.0052 and 0.0095 for description in terms of $p_{av}$ and $p_i$, respectively, despite complex kinetics and the simplest model. Even the zigzags in Fig. 5a,c, which arise from pressure reductions during torsion, are well reproduced. All possible PTs are shown between each pair of threshold pressures in purple; however, only those occur for which a corresponding parent phase exists. Also, plots in Fig. 6 present rates $r_{i \to j} = \frac{dc_{i \to j}}{dq}$ versus $p_{av}$ and $q$ for the descriptions in terms of averaged and local pressures. They are especially valuable because they cannot be determined experimentally but provide important insight into occurring PTs, revealing rich “life” hidden from net measurements. Note that the areas below the $r_{i \to j}(q)$ plots represent the total volume fractions transformed from phase $i$ to $j$, and they are not limited to 1.

Let us analyze results for $r$= 70 μm. Based on kinetic coefficients in Table III for the averaged description, direct PTs Ge-I→Ge-II and Ge-III→Ge-II are slow, and four others are fast, for the same pressure deviations from the threshold pressures and amounts of the parent phases. For the local description, Ge-I→Ge-II is very slow, Ge-III→Ge-II is slow, Ge-II→Ge-I does not occur at all for this $p$-$q$ loading path (i.e., $p_{\varepsilon,l}^{2 \to 1} < 8.4$ GPa, which is the minimum pressure in Ge-II (Table III)), Ge-III→Ge-I does not occurs as well due to the same reason, and the other three are fast.

The minimum pressure at which Ge-I→Ge-II PT starts is $p_{\varepsilon,l}^{1 \to 2} = 1.50$ GPa (like in the experiment) and an even lower value $p_{\varepsilon}^{1 \to 2} = 1.17$ GPa in the averaged description. Below this threshold, only three strain-induced reverse PTs are possible. Since the initial phase is Ge-I and there are no PTs from Ge-I, there are no PTs below $p_{\varepsilon}^{1 \to 2}$ and $p_{\varepsilon,l}^{1 \to 2}$ (Fig. 5). Above $p_{\varepsilon}^{1 \to 2}$ and $p_{\varepsilon,l}^{1 \to 2}$, Ge-I→Ge-II PT is present for all pressures.

First, let us analyze the description in terms of averaged pressures (Fig. 5a,b). In the pressure range next to $p_{\varepsilon}^{1 \to 2}$, 4 PTs, Ge-I↔Ge-II, Ge-III→Ge-I, and Ge-II→Ge-III, occur; i.e., Ge-III is also present above 1.17 GPa but in a very small and experimentally undetectable amount. Rates $r_{1 \to 2} > r_{2 \to 1}$ grow linearly with pressure and $q$ and are quite essential, but the difference is relatively small. The resultant Ge-II almost completely transforms to Ge-III, which, however, immediately transforms back to Ge-I. Thus, complex direct-reverse Ge-I↔Ge-II and cyclic Ge-I→Ge-II→Ge-III→Ge-I PTs are revealed, including two reverse PTs Ge-II→Ge-III→Ge-I, i.e., despite the very small measured $c_2$ and undetectable $c_3$, a significant amount of mutually compensating PT events occur in the material. This implies producing a large number of dislocation pileups with strong stress concentrators at their tips. Thus, nucleating Ge-II at applied pressures 9.1 GPa below the PT pressure under hydrostatic conditions requires a very strong compressive stress concentrator. This is confirmed by the pressure in the Ge-II nucleus being 7.6 GPa higher than the applied pressure, despite the 18% volume reduction due to Ge-I→Ge-II PT. Ge-II localizes at the tip of the dislocation pileup in the region of compressive stresses, producing a complexion[65-67]. Reverse Ge-II→Ge-I PT occurs at the tip of similar dislocation pileups, but in the region with tensile stresses. Due to small amount of Ge-II, most probable that dislocations are in Ge-I and pileup at I-II phase interface, producing a strong stress concentrator within Ge-II and causing reverse PT to Ge-I by I-II phase interface shift. Since nucleation of Ge-I is not required and there is no need to overcome the nucleation barrier due to interfacial energy, a much lower concentrator is needed. A similar mechanism should operate for the appearance of Ge-III nuclei at the tip of the dislocation pileups at the I-II phase interface in the region of tensile stresses during reverse Ge-II→Ge-III PT; however, a stronger stress concentrator is required to overcome the nucleation barrier. Finally, reverse Ge-III→Ge-I PT could be caused by the lower stress concentrators at the tips of the dislocation pileup at I-III phase interfaces, in the region of tensile stresses, reducing small Ge-III nuclei to their disappearance. This is the first detection of the simultaneous direct-reverse and cyclic PTs, while in the model, but model consistent with complex experimental data.

Crossing the next thresholds $p_{\varepsilon}^{3\rightarrow 2} =$3.32 GPa (adding direct PT Ge-III→Ge-II) leads to 5 PTs Ge-I↔Ge-II, Ge-III→Ge-I, and Ge-II↔Ge-III. Rates $r_{1\rightarrow 2} > r_{2\rightarrow 1}$ continue to grow almost linearly with pressure and $q$. The resultant Ge-II almost completely transforms to Ge-III, which immediately mostly transforms back to Ge-I and partially to Ge-II. Thus, complex direct-reverse Ge-I↔Ge-II and Ge-III→Ge-II and cyclic Ge-I→Ge-II→Ge-III→Ge-I PTs proceed, including two reverse PTs Ge-II→Ge-III→Ge-I. Still, the amount of Ge-II and III is very small, and the local pressure in Ge-II is 9.1-9.3 GPa. Till now, compression without torsion was applied.

After this, threshold $p_{\varepsilon}^{3\rightarrow 1} =$4.92 GPa (eliminating reverse PT Ge-III→Ge-I) is crossed, leading to 4 PTs Ge-I↔Ge-II↔Ge-III. There is still a very small increment in $c_2$ (initially due to $r_{1\rightarrow 2} > r_{2\rightarrow 1}$ but $r_{2\rightarrow 3} > r_{3\rightarrow 2}$ and then due to crossover to $r_{1\rightarrow 2} < r_{2\rightarrow 1}$ but $r_{2\rightarrow 3} < r_{3\rightarrow 2}$) and an increment of ≈0.15 in $c_3$ via two-stage PT Ge-I→Ge-II→Ge-III. These PTs occurred during torsion, during which Ge-III became detectable in the experiment and grew by ≈0.15 (initially due to $r_{2\rightarrow 3} > r_{3\rightarrow 2}$, then due to crossover to $r_{2\rightarrow 3} < r_{3\rightarrow 2}$), followed by compression with a small increase in $c_2$ and $c_3$. Local pressures in Ge-II and III were in the ranges 8.5-8.8 and 5.5-6.1 GPA, respectively. This implies that Ge-III nucleated in Ge-II via the reverse PT at the tip of the dislocation pileup in the region of tensile stresses; most probable that dislocations are in Ge-I and pileup at I-II phase interface, producing a strong stress concentrator within Ge-II and causing nucleation and some growth of Ge-III. This is the first experimental detection of the reverse strain-induced PT, and the reduction in pressure in Ge-III by 3 GPa in comparison with the pressure in the parent phase, despite 9.2% volume increase, is consistent with strong tensile stress concentration at the tip of the dislocation pileup.

For the next compression stage, the threshold $p_\varepsilon^{2\rightarrow3} = 5.89$ GPa eliminates the reverse PT Ge-II→Ge-III, leading to 3 PTs Ge-I↔Ge-II and Ge-III→Ge-II. This results in a slight increase in Ge-I and II and a slight decrease in Ge-III. Due to discrete experimental pressure points, an increase in Ge-I and a decrease in Ge-III are not observed; they do not change.

Next, during compression, crossing the threshold $p_\varepsilon^{1\rightarrow3} = 6.60$ GPa adds direct PT Ge-I→Ge-III leading to 4 PTs: Ge-I↔Ge-II, Ge-III→Ge-II, and Ge-I→Ge-III. This leads to a small increase in Ge-II (due to $r_{3\rightarrow2} + r_{1\rightarrow2} > r_{2\rightarrow1}$) and Ge-III (due to $r_{1\rightarrow3} > r_{3\rightarrow2}$) and a reduction in Ge-I (due to $r_{2\rightarrow1} < r_{1\rightarrow2} + r_{1\rightarrow3}$). Due to large $r_{2\rightarrow1}$, growth of Ge-III occurs via Ge-II→Ge-I→Ge-III. Then, a sharp increase in Ge-III to $c_3 = 0.72$ (due to accumulation of $r_{1\rightarrow3} > r_{3\rightarrow2}$) and reduction in Ge-I to $c_1 = 0.21$ (due to accumulation of $r_{2\rightarrow1} < r_{1\rightarrow2} + r_{1\rightarrow3}$ despite decrease in $r_{1\rightarrow2}$) and small increase in Ge-II (due to $r_{3\rightarrow2} + r_{1\rightarrow2} > r_{2\rightarrow1}$) during the following torsion increment by $20^0$ occur. Then during the following torsion and compression, Ge-III was practically steady (due to $r_{1\rightarrow3} \cong r_{3\rightarrow2}$) and a small increase in $c_2$ and reduction in $c_1$ took place. Next, due to closeness to $p_\varepsilon^{2\rightarrow1} = 9.17$ GPa, $r_{2\rightarrow1} \cong r_{1\rightarrow3}$ sharply reduces to zero, leading to disappearance of Ge-I (slightly above $p_\varepsilon^{2\rightarrow1}$) and $r_{1\rightarrow2} = 0$. For $p > p_\varepsilon^{2\rightarrow1}$ and disappearance of Ge-I, direct Ge-III→Ge-II PT occurs only till completion, while two other possible PTs, Ge-I→Ge-II and Ge-I→Ge-III do not occur due to lack of Ge-I.

Note that below $p_\varepsilon^{1\rightarrow3} = 6.60$ GPa, when Ge-III appears due to reverse PT from Ge-II, pressure in Ge-III is 1.9-3.3 GPa lower than in Ge-II (Table II), consistent with the concentration of tensile stresses at the tip of a dislocation pileup. For $p_{av} \geq 7.5$ GPa, when a large increment of Ge-III was added from Ge-I, which requires concentration of compressive stresses, the pressure difference in Ge-II and Ge-III was reduced to 0.9-1.2 GPa, also consistent with pressure in Ge-III being larger than in Ge-I by 1 GPa during the main increment of $c_3$ at $p_{av} \geq 7.5$ GPa. Relatively small stress concentration in Ge-I for transforming it to Ge-III is because of large $c_3 = 0.72$, which must include essential growth away from stress concentrators, and averaging over the entire Ge-III. It is evident from this jump-like increase in $c_3$, that Ge-I→Ge-III PT is nucleation-controlled.

Fig. 7 presents the steady volume fraction of phases $c_{si}$ versus constant averaged pressure $p_{av}$ based on Eq. (3) with superimposed experimental points from Fig. 5a. For $1.17 \leq p_{av} \leq 3.32$ GPa, $c_{s2}$ is slightly larger than $c_{s3}$, then $c_{s3}$ is getting larger, and both are very small before approaching $p_\varepsilon^{3\rightarrow 2}$. This should lead to interesting complexion structures, with dislocation pile-up tips decorated by Ge-II and Ge-III in regions of compressive and tensile stress, respectively. Plot $c_{s3}(p_{av})$ is very tricky. There is a sharp growth up to $c_{s3} = 0.26$ while approaching $p_\varepsilon^{3\rightarrow 2}$, followed by an almost linear drop to zero at $p_\varepsilon^{2\rightarrow 3}$, while in experiment $c_3 = 0.13 - 0.16$. This (and other) deviation of $c_{s3}$ from their experimental values is due to different loading paths $p_{av} - q$ and insufficient $q$ to reach steady state. The most intriguing is the Ge-III-free gap of 0.71 GPa between $p_\varepsilon^{2\rightarrow 3}$ and $p_\varepsilon^{1\rightarrow 3}$, where $c_{s3} = 0$ because there are no PT to Ge-III but there is Ge-III→ Ge-II PT, and very small $c_{s2}$. Experimental points are absent in this narrow gap leading to impression of plateau due to $c_2$=0.16 for 6.8 GPa, and in simulations in Fig. 5a $c_3$ reduces from 0.16 to 0.09. Interestingly, HPT experiments on Ge with very large rotations in[1,42-44] is performed at nominal pressure (force divided by area) of 6 GPa corresponding to $c_2$=0, where observed Ge-III could appear after unloading only. However, due to rough pressure estimate and pressure heterogeneity, actual $c_{s3}$ in different points can vary from zero to 0.77, giving any value depending on volume involved in XRD measurements. Very interesting variation of $c_{s3}$ between $p_\varepsilon^{1\rightarrow 3}$ and $p_\varepsilon^{2\rightarrow 1}$ is observed, from zero to maximum of 0.77 and down to zero. Due to large gradients near zeros, there is large undershooting in experiment near $p_\varepsilon^{1\rightarrow 3}$ and large overshooting in simulations in Fig. 5a at $p_\varepsilon^{2\rightarrow 1}$ compared with $c_{s3}$. Higher instant values of $c_i$ than $c_{si}$, if desired, show that traditional wisdom, the larger the plastic strain the better, does not work; plastic strain must be optimal. To keep higher $c_3$, reached in experiment, at higher pressures where $c_{s3}$ is significantly lower, loading path must include pressure increase with minimum or absent plastic strain, i.e., at least should not include twisting. However, Figs. 7b,c show that even at constant pressure and starting with $c_3 = 0$ or 0.26, $c_3 \cong 0.7$ could be reached, much higher than $c_{s3} = 0.25$, because of fast growth of $c_3$ and slow growth of $c_2$ at small $q$ and crossover at larger $q$. Eqs. (1)-(3), the stationary solution in Fig. 7, and examples of non-stationary solutions in Figs. for the strain/defect-induced material synthesis.

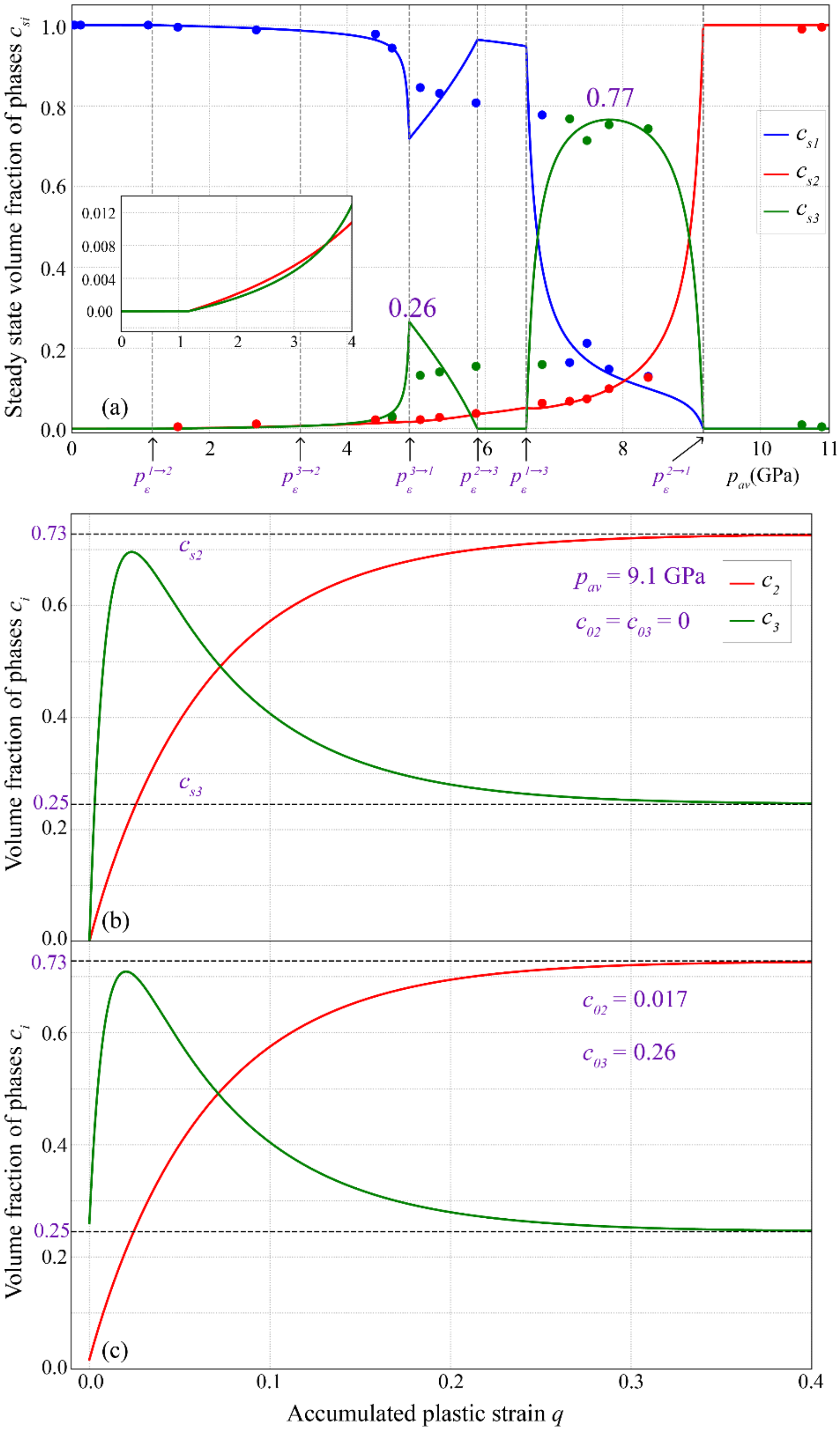

**Fig. 7. Calculated transformation kinetics and steady states for $r$=70 μm.** (a) Steady volume fraction of phases versus averaged pressure $p_{av}$ based on Eq. (3) with superimposed experimental points from Fig. 5. Insert zooms region below 4 GPa. Steady states can be reached at large plastic straining at fixed pressures. (b) Kinetics $c_3(q)$ and $c_2(q)$ for constant $p_{av} =$9.1 GPa which shows significant overshoot above the steady value of 0.25 to $c_3 = 0.7$.

Except for the initial PTs within Ge-I, the analysis of the PT ranges and rates calculated in terms of local pressures is not as straightforward as in terms of $p_{av}$. While we can express the results for $c_i$ and $r_{i \to j}$ versus $p_{av}$ (Figs. 4 c and 5 c) and compare with experimental points for $c_i$, we cannot place critical PT pressures $p_{\varepsilon,l}^{i \to j}$ and analyze ranges of different PTs due to differences between local pressures in phases and averaged pressures. If we plot $c_i$ and $r_{i \to j}$ versus local $p_i$, we can place critical PT pressures $p_{\varepsilon,l}^{i \to j}$ and ranges of different PTs, but we will not know from these plots which PTs occur simultaneously. We can analyze PTs and their rates using plot $c_i$ and $r_{i \to j}$ versus $q$, and also using experimental plots $p_i(q)$ and $p_{av}(q)$ (Fig. 4), connect them to pressures. While we cannot plot critical pressures and PT ranges on plots versus $q$, we can plot them as horizontal lines on plots $p_i(q)$.

## Transformation-induced plasticity (TRIP) for multiple direct-reverse PTs

For PT under shear (deviatoric) stresses $S_{kl}$, Volumetric transformation strain $\varepsilon_0$ produces internal stresses, which in combination with applied shear (deviatoric) stresses $S_{kl}$ (even when $S_{kl}$ are below the yield strength) cause TRIP[68]. TRIP deformation rate tensor is described by equation $d_{kl}^{TRIP} = \lambda|\varepsilon_0|S_{kl}|\dot{c}|$ with $\lambda$ for a proportionality factor, which is independent of the signs of $\varepsilon_0$ and $\dot{c}$. For several PTs, their contributions to TRIP are combined. Based on experiments, there are two independent volume fractions, $c_2$ and $c_3$, and traditionally expression for TRIP should contain 2 terms. However, our experimentally verified by experiments kinetic model (1)-(2) involves 6 PTs, and proper generalization is

$$
\begin{aligned}
d_{kl}^{TRIP} = {} & |\varepsilon_0^{1 \to 2}|S_{kl}(\lambda^{1 \to 2}\,|\dot{c}^{1 \to 2}| + \lambda^{2 \to 1}\,|\dot{c}^{2 \to 1}|) + |\varepsilon_0^{1 \to 3}|S_{kl}(\lambda^{1 \to 3}\,|\dot{c}^{1 \to 3}| + \lambda^{3 \to 1}\,|\dot{c}^{3 \to 1}|) \\
& + |\varepsilon_0^{2 \to 3}|S_{kl}(\lambda^{2 \to 3}\,|\dot{c}^{2 \to 3}| + \lambda^{3 \to 2}\,|\dot{c}^{3 \to 2}|).
\end{aligned} \tag{5}
$$

The key point of Eq. (5) is that since all 6 PTs occur simultaneously in different parts of the representative volume and TRIP for each is independent of the sign of $\varepsilon_0^{i \to j}$ and $\dot{c}^{i \to j}$, all 6 contributions add. Due to simultaneous direct-reverse PT, $\dot{c}^{i \to j}$ are much larger than $\dot{c}_i$, the resultant TRIP is much larger than could be expected from experiment. For example, for $p_{av} \leq 6.6$ GPa, resultant $c_2$ and $c_3$ are small (Fig. 5), but individual $r_{i \to j}$ are much larger, and TRIP must be large. TRIP adds to traditional plastic strain due to applied stresses and contributes to $q$ and strain-controlled kinetics Eqs. (1), (2), (4).

## Discussion and concluding remarks

This work opens a new field of quantitative coupled in situ experimental and theoretical studies of the kinetics of multiple direct-reverse strain-induced PTs under high pressure. Despite the practical importance and existing theoretical predictions of simultaneous direct-reverse strain-induced PTs[25,63,64], they were not observed experimentally even for two-phase systems. The only description of the kinetics of strain-induced PT was achieved for a single α→ω PT in Zr only[46-48]. The only in situ XRD measurement of the volume fraction of multiple phases in RDAC was done for Si[16], but without thickness measurements, mostly with smooth anvils, and the volume fraction of Si-III was very small. Thus, plastic strain could not be determined, and kinetic modelling was not performed, which complicated interpretations. For Ge, we are not aware of the in situ detected Ge-III during plastic straining or measured volume fractions of phases. Here, we used rough anvils and in situ measured pressure in phases, volume fraction of phases, and sample thickness, which allowed us to determine plastic strain and quantitatively characterize multiphase strain-induced PTs between Ge-I, Ge-II, and Ge-III. We detected Ge-III at 4.7 GPa, and reached $c_{s3} = 0.77$ at 7.2 GPa. Obtained experimental evolution of $c_{s3}$ is very nontrivial, non-monotonous, with plateaus, sharp growth and drop. However, for a three-phase system, it is practically impossible to find which phase transforms to which, and find threshold pressures $p_{\varepsilon}^{i \rightarrow j}$, except for the first PT. Therefore, we simplified and advanced for description in terms of local pressures in phases our dislocation pileup mechanism-based kinetic equations[64], which were never applied to real materials. The model perfectly described all kinetic data in terms of averaged and local pressures, for complex compression and torsion paths, and even with reducing pressure during the torsion. In such a way, we obtained all 6 threshold pressures $p_{\varepsilon}^{i \rightarrow j}$ and kinetic parameters, found all 6 individual PT rates $r_{i \rightarrow j}$ between phases, explicitly found which phase transforms to which and with which rate, and found unexpected phenomena and interpretations. In particular, Ge-II appears at slightly lower pressure, 1.17 instead of 1.5 GPa. Ge-III appears also 1.17 GPa as a reverse PT from Ge-II instead of 4.7 GPa, and at 6.60 GPa from Ge-I. For several pressure ranges, quite large rates of direct-reverse PTs was found with a small net result, e.g., for Ge-I↔Ge-II up to 6.6 GPa. Moreover, cyclic PTs Ge-I→Ge-II→Ge-III→Ge-I were revealed with small resultant volume fractions. Note that this is not a science fiction, because cyclic strain-induced PTs between amorphous Si, Si-I, and Si-IV phases in a shear band were revealed using molecular dynamics simulations[69].

Found steady values $c_{si}(p_{av})$ bring new inside of which compositions can be achieved at sufficiently large plastic deformations for each pressure. For Ge-III, it is very tricky, with a narrow Ge-III-free gap, non-monotonous segments, and large gradients. It uncovers potential errors in planning and interpreting ex-situ experiments, like HPT. Compared with experiments and simulated kinetics, one can find the maximum possible deviation from the steady values $c_{si}$ toward the desired composition. It is shown that traditional wisdom, the larger the plastic strain the better, is not supported; plastic strain must be optimal. In particular, Figs. 7b,c demonstrate that at 9.1 GPa and starting with $c_3 = 0$ or 0.26, $c_3 = 0.7$ could be reached, much higher than $c_{s3} = 0.25$.

Our results also significantly contributed to the experimental justification of the dislocation pileup nucleation mechanism. Indirect confirmation comes from good correspondence between dislocation pileup nucleation mechanism-based model for three phase system, for complex compression-torsion loading, even including pressure reduction during torsion, utilizing local and averaged stresses. Direct confirmation follows from the pressure in small volumes of Ge-II being 7.4-7.6 GPa higher than the applied pressure and pressure in Ge-I, despite 18% of volume decrease. Such a strong pressure concentration can be caused by tip of dislocation pileup only, in the region with high compressive stresses. Another direct confirmation is that pressure in Ge-III at the onset of its formation at both $r = 0$ and 70 μm, is 3.1 GPa lower than in the parent Ge-II, despite 9.2% of volume increase, confirming nucleation during the reverse PT at the tip of dislocation pileup in the region with tensile stresses.

One may say that small volume fraction of phases, direct-reverse PTs with a small net result, cyclic PTs, and individual PT rates $r_{i \to j}$, while academically interesting but have no practical effects. However, this is not true. Without knowing all rates $r_{i \to j}$, one cannot understand and interpret all occurring PTs. Even small, undetectable with XRD volume fraction of phases, localized at the tips of dislocation pileups and produced complexions, can change mechanical and electronic properties. We have also generalized equation for the TRIP rate for multiphase materials, and it appears that TRIP rate strongly depends on the magnitude of each individual transformation rate, producing unexpected strong contribution.

For strain-controlled experiments, like compression and torsion in RDAC, it is difficult to separate TRIP from traditional plasticity (however, this was done for single PT cubic BN→wirtzitic BN[70]), but this can be done for stress-controlled PTs, for which traditional plastic strain is absent. Study of stress-induced PTs in elastoplastic materials require completely different theory and computational approaches[71-73]. Since PT causes TRIP and TRIP, in turn, causes strain-induced PTs, this results in positive mechanochemical feedback and self-blowing-up PT-deformational processes. For single PT, they were used to explain intensification of PT in BN[70] and chemical reactions in ceramics[74], transformation-shear bands in fullerene[75], and the mechanism of the deep-focus earthquakes due to olivine-spinel PT[29]. Eq. (5) shows that if simultaneous direct-reverse or/and multiple PTs occur, TRIP and self-blowing-up effect can be significantly larger. Another application of Eq. (5) is that PTs with large volume change (e.g., in BN, C, Ge, and Si) and corresponding TRIP in inclusions in strong brittle materials (e.g., armor ceramics) can be used for energy absorption and providing some plasticity[3]. Simultaneous direct-reverse and multiple PTs can significantly magnify these effects.

Various other important outcomes from this work are enumerated at the end of Introduction. Eqs. (1)-(3), the stationary solution in Fig. 7, and examples of non-stationary solutions in Figs. 5-7 represents the basis for finding an optimal loading program for manipulation of PT path to obtain the desired phases and their mixtures, i.e., for the strain/defect-induced synthesis of single phases and nanocomposites. Much lower PT pressures for strain-induced PTs in Ge than under hydrostatic conditions, implies many potential applications. One of them is quantitative modeling of surface treatment (polishing, cutting, lapping, scratching, etc.) of strong brittle semiconductors and developing regimes of ductile machining. In this regime, PTs from brittle phase I to ductile metallic phase II and amorphous phase are used to provide mechanism of plasticity and reducing surface damage in Ge and Si[26,27]. We did not observe amorphous Ge but revealed multiple direct-reverse and cyclic PTs between 3 phases and corresponding strong TRIP should provide additional mechanism of plasticity. Also, modeling of surface processing was based on the concept of pressure-induced PTs and PT pressure of ~10 GPa. Utilizing concept and obtained kinetics of multiphase strain-induced PTs with much lower PT pressures may revolutionize this field. Also, the observed very low PT pressures lead to causing that some PTs in NEMS/MEMS may be observed during contact sliding and friction and should be considered or avoided. On the other hand, complexion phases at dislocation pileups may have both positive or negative effects on material properties and should be studied.

## Methods

Polycrystalline Ge ($\geq$ 99.99 % purity, trace metal basis), obtained from Sigma-Aldrich, was thoroughly blended using an agate mortar and pestle. The grinding was performed around three hours inside the glovebox under an argon atmosphere to get the fine powder without oxidation. For high-pressure torsion experiments on Ge, we used RDAC from DAC Tools, LLC, IL. We used a pair of diamond anvils with a culet size of 300 μm and a roughened surface with an asperity of about 400 nm (instead of the traditional 10 nm), prepared for us by lapping by Almax easyLab, to increase the contact friction stress between the sample and the diamond culet surface to the maximum possible value, equal to the yield strength in shear. A 270 μm thick stainless-steel gasket was pre-indented to a thickness of 144 μm, and a 180 μm diameter hole was drilled at its center using the laser drilling facility at HPCAT[76]. The gasket with the central hole was placed between two opposing diamond anvils of the RDAC to form the sample chamber. Ge powder was well packed inside the sample chamber so that the gasket hole was filled completely. Pressure-transmitting medium was not used for this non-hydrostatic compression and shear experiment.

In situ angle-dispersive axial XRD measurements under compression and shear were performed at beamline 16-ID-B of HPCAT, Advanced Photon Source, with an X-ray wavelength of 0.3445 Å. The incident X-ray beam was focused to a spot size of 1.3 μm × 1.9 μm onto the sample, and the X-ray diffraction patterns were collected by a PILATUS3 X 2M CdTe detector in a forward scattering geometry. Pressure was applied to the sample in the RDAC by a gas membrane. The time profile for torsion was designed in DT Move software (DAC Tools, LLC, IL). The RDAC was driven by a Teknic motor (model number: CPM-SCHP-2311S-ELNB) coupled to a gearbox (model number: 023PLX7000-XX-23N12). To synchronize XRD data collection with shear, the motor was triggered by the PILATUS3 detector via a delay generator (Berkeley Nucleonic model 505). The minimum data collection time for the X-ray diffraction and the absorption was 10 ms throughout the whole experiment. We collected the data along the sample diameter with a 10 μm step size during, before and after each torsion. The 2D-XRD images were converted into intensity vs. $2\theta$ profiles using Dioptas software[77] and post-processed with Materials Analysis Using Diffraction (MAUD) to determine the lattice parameters, volume fractions, crystallite size, and microstrain by the Rietveld refinement method[78]. Rietveld refinement was performed in MAUD using the same procedure as in our previous axial XRD studies[16,60,79,80]. The pressures in Ge-I, Ge-II, and Ge-III were determined using their respective equations of state reported in the literature[81,82,83] for both hydrostatic and nonhydrostatic compression experiments.

The thickness of the sample along the various compression and shear p-q paths was determined by one-dimensional X-ray absorption, as in our previous studies[46,79,80]. At the 16-ID-B beamline, an ion chamber about 1 cm long monitors the incident X-ray counts entering the hutch. The X-ray beam then passes through the focusing mirrors, the pinhole assembly and the sample assembly, and a PIN diode at the beam stop measures the transmitted intensity. The current from each counter is converted to a 0-5 V signal by a current preamplifier, passed to a voltage-to-frequency converter and counted by a scaler.

The sample thickness $t$ was obtained from the Beer-Lambert law[84]:

$$I_t = CI_0e^{\mu_m \rho t}$$

Where $I_0$ is the count at the ion chamber, $I_t$ is the count measured at the PIN diode, $\mu_m$ is the mass attenuation coefficient and $\rho$ is the density. The factor $C$ accounts for all losses between the ion chamber and the PIN diode, including the mirrors, windows and diamond anvils. We determined $C$ from the measured thicknesses of the initial and the recovered samples. The value of $C$ obtained from the recovered sample was then used to calculate the thickness at high pressure and during shear, which also accounts for fluctuations in the counts at the ion chamber and the PIN diode. Since Ge-I, Ge-II and Ge-III are all elemental Ge and the X-ray energy (35.99 keV) is far above the Ge *K* edge (11.1 keV), a single value $\mu_m$ = 8.33 $cm^2/g$ was used for all phases[85]. The density was taken as the volume fraction-weighted average, $\rho = c_1\rho_1 + c_2\rho_2 + c_3\rho_3$. The density $\rho_i$ and the volume fraction $c_i$ of each phase were obtained from Rietveld refinement of the XRD data.

The axial strain was calculated as $\varepsilon_n = \ln(\frac{h_0}{h})$, where $h_0$ is the initial thickness and $h$ is the current thickness. The shear strain $\gamma$ was obtained as the sum of the increments $\Delta\gamma = r\Delta\varphi/h_{avg}$ over all rotation steps. Here $r$ is the radial distance from the sample center, $\Delta\varphi$ is the rotation angle per step in radians, $h_{avg}$ is the average thickness before and after the anvil rotation[3]. The accumulated plastic strain $q$ was obtained by summing the increments $\Delta q = \sqrt{(\Delta\varepsilon_n^2 + \Delta\gamma^2/3)}$[3,46].

## Acknowledgements

V. I. L acknowledges ARO (W911NF2420145), NSF (DMR-2246991 and CMMI-2519764), and Iowa State University (Murray Harpole Chair in Engineering). This work is performed at HPCAT (Sector 16), Advanced Photon Source (APS), and Argonne National Laboratory. HPCAT operations are supported by DOE-NNSA’s Office of Experimental Science. The Advanced Photon Source is a U. S. Department of Energy (DOE) Office of Science User Facility operated for the DOE Office of Science by Argonne National Laboratory under Contract No. DE-AC02-06CH11357. We thank C. Kenney-Benson for his assistance with the glovebox during sample grinding at HPCAT.

## Author Contributions

M.S. and S.Y. performed the experiments. M.S. post-processed and analyzed the data. V.I.L. conceived the study, supervised the project, and developed theoretical analysis. V.I.L. and M.S analyzed the results. A.D. performed modeling. D.S and C.P. assisted with experiments at HPCAT.